\documentclass[twocolumn,trackchanges]{aastex701}

\usepackage{amsmath}
\usepackage{physics}

\begin{document}

\title{Scaling of The Shock Formation Time of Alfvén Waves in Thermally Misbalanced Solar Plasmas}

\author[orcid=0009-0000-3576-3583,gname=Seyed Mahmood,sname='Hejazi']{S. M. Hejazi}
\affiliation{Department of Physics, Institute for Advanced Studies in Basic Sciences (IASBS), Zanjan 1159-45195, Iran} 
\email[show]{s.m.hejazi@iasbs.ac.ir}
\correspondingauthor{S. M. Hejazi} 

\author[orcid=0000-0001-8271-8160]{S. Nasiri} 
\affiliation{Department of Physics, Institute for Advanced Studies in Basic Sciences (IASBS), Zanjan 1159-45195, Iran}
\email{nasiri@iasbs.ac.ir}

\author[orcid=0009-0005-2103-372X]{S. Vasheghani Farahani}
\affiliation{Department of Physics, Tafresh University, Tafresh 39518 79611, Iran}
\email{s.vasheghanifarahani@tafreshu.ac.ir}

\begin{abstract}

We investigate the physical conditions governing the formation of Alfv\'{e}n shocks in thermally misbalanced active regions of the solar atmosphere. We flag out a pivotal regime that outlines whether Alfv\'{e}n waves experience shocks, resulting in coronal heating or survive, possibly contributing to solar wind acceleration. The weakly nonlinear coupling of Alfv\'{e}n waves with induced compressive perturbations is governed by the physical conditions from the photosphere to the corona. The obtained generalized evolutionary equation suitable for thermally active magnetic cylindrical structures experiencing thermal misbalance illustrates that the plasma-$\beta$ and the thermal misbalance timescale ratio play a dominant role via the nonlinear steepening coefficient. The coupling produces a suppressed Alfv\'{e}n shock regime, in which the shock time diverges, while the steepening direction reverses across this point. The results open a seismological route to the heating function through the observed incidence of Alfv\'{e}n shocks, and suggest that waves surviving in this suppressed regime may persist toward the heliosphere, where their eventual dissipation may, speculatively, be of interest for the anomalously energetic particle populations recently detected. Seismologically, for waves whose heating and cooling timescale ratio remains close to the suppressed Alfv\'{e}n shock condition, shock formation would be delayed until it occurs near the heliosphere, which could be an indication of solar wind acceleration.

\end{abstract}


\section{Introduction} 

Magnetohydrodynamic (MHD) waves provide one of the most reliable frameworks for describing oscillatory motions and their phenomenology in both natural and laboratory plasmas. They also serve as an efficient diagnostic tool for inferring plasma characteristics, an approach known as plasma seismology \citep{2020ARA&A..58..441N}. A significant MHD wave present in plasma environments is the Alfv\'{e}n wave \citep{1947MNRAS.107..211A}. Alfv\'{e}n waves exhibit incompressible transverse magnetic field perturbations that act as efficient non-thermal carriers of energy in the solar atmosphere. Thus, understanding their nature and propagation characteristics is important for both the theory and the seismology of coronal magnetic structures, particularly in relation to coronal heating \citep{2020SSRv..216..140V} and solar wind acceleration \citep{2019ARA&A..57..157C}. Alfv\'{e}n waves propagating from the lower to the outer solar atmosphere are widely considered to contribute to coronal heating and solar wind acceleration \citep[e.g.][]{2024Sci...385..962R,2026SSRv..222...14B}. In the lower atmosphere, where the plasma-$\beta$ approaches unity, mode conversion from fast and slow magnetoacoustic modes can generate Alfv\'{e}n modes in the bulk \citep{2012ApJ...746...68K}. Under suitable conditions, these waves steepen into shocks, where Alfv\'{e}n shock dissipation is regarded as a highly efficient way of converting wave energy into heat \citep{2025ApJ...981....6H}. Observationally, Alfv\'{e}n waves are difficult to detect because they do not perturb the density, and they can be confused with kink waves \citep{2008ApJ...676L..73V}. Nonetheless, \citet{2018NatPh..14..480G} identified more than half a million Alfv\'{e}n shock signals in a chromospheric sunspot umbra within a 135-minute interval. Because their analysis covered only a short time span and a small area, the total detected shock population could probably be regarded as the tip of an iceberg.

Of the available theoretical descriptions of Alfv\'{e}n waves, the torsional interpretation \citep{2010A&A...517A..29V} best suits its phenomenology, as it removes the deficiencies of plane shear models \citep{2012A&A...544A.127V,2010A&A...517A..29V,2026NatAs..10...42M}. It is instructive to note that nonlinear torsional Alfv\'{e}n wave propagation in adiabatic jets experiences steepening independent of the plasma-$\beta$ as long as the external medium is vacuum \citep{2012A&A...544A.127V}. However, when the medium external to the jet experiences perturbations, even in adiabatic conditions the nonlinear cascade goes plasma-$\beta$ dependent \citep{2021ApJ...906...70F}. In either magnetically or thermally turbulent environments in which the non-adiabatic characteristic of thermal misbalance (TM) or the coupled interplay of heating and radiative cooling is not balanced \citep{2021PPCF...63l4008K}, a uniform radiatively cooling medium can be thermally unstable under a broad range of conditions giving rise to condensations of enhanced density and reduced temperature \citep{1965ApJ...142..531F}. This fact provides the motive for the present study to examine shock formation of torsional Alfv\'{e}n waves propagating in thermally misbalanced solar plasma structures. In this regard, the terms connected to the thermal misbalance enter the energy equation through density and temperature perturbations. As a result, some compressive motions couple with the system as extra degrees of freedom, bringing in physical mechanisms and knowledge that advance various aspects of solar physics research; namely, mode conversion \citep{2021SoPh..296...98B}, nonlinear coupling of MHD waves \citep{2023Physi...5..331B,2024RSPTA.38230222B}, negative energy waves \citep{1995JPlPh..54..149R,2020ApJ...896...21Y,2021ApJ...918...77P}, creation of quasi-periodic wave trains \citep{2016ApJ...824....8K,Zavershinskii2019,2020PhPl...27c2110P}, and phase shifts of magnetoacoustic waves \citep{2021SoPh..296..105P,2022BLPI...49..282M,2022SoPh..297....5P}.

Before proceeding to our model and aims which deal with the effects of thermal misbalance on the shock formation of torsional Alfv\'{e}n waves, it is instructive to glance over the models and results developed prior to the present study that have provided the motive for conducting this research. Interestingly, \citet{2000ApJ...528..767N} derived a weakly nonlinear evolutionary equation for fast and slow magnetoacoustic waves in a quasi-isentropic plasma, showing that the sign of the thermal misbalance term determines whether the medium acts as a dissipative or an active medium, respectively damping or amplifying the wave and correspondingly delaying or hastening shock formation. Subsequently, \citet{2016ApJ...824....8K} and \citet{2017ApJ...849...62N} took another step and derived Burgers-type evolutionary equations for slow magnetoacoustic waves accounting for thermal conduction, viscosity, and thermal misbalance simultaneously. In this line, \citet{Kolotkov2019} showed that the characteristic timescales of thermal misbalance can drive slow magnetoacoustic oscillations into regimes of enhanced damping, suppressed damping, or acoustic over-stability. Subsequent studies established that these characteristic timescales are typically comparable to the periods of observed coronal slow waves \citep{Zavershinskii2019,Kolotkov2020}, and that thermal misbalance can even account for the suppressed damping of fundamental fast kink oscillations as decayless kink modes within cylindrical magnetic flux tubes \citep{2025A&A...694A.278H}. It is known that sensitivity to thermal misbalance is intrinsically linked to compressibility and therefore does not extend to Alfv\'{e}n waves in the linear regime. Nonetheless, in the nonlinear regime, Alfv\'{e}n waves do perturb neighbouring sites \citep{2011A&A...526A..80V} even under ideal conditions. However, \citet{2000ApJ...528..767N} explicitly demonstrated that the Alfv\'{e}nic component of the perturbed system remains decoupled from the non-adiabatic terms up to the quadratic order. This decoupling arises because linear Alfv\'{e}n waves perturb only the transverse velocity and magnetic field components, leaving the plasma density, pressure, and temperature unperturbed. This leads us to conclude that thermal misbalance can influence Alfv\'{e}n wave dynamics only indirectly, through the compressive motions that the waves themselves generate. The fact of the matter is that the compressive motions are induced by the ponderomotive force \citep{1971JGR....76.5155H,2011A&A...526A..80V}. Recent studies have shown this indirect channel to be significant. 

\citet{2020SoPh..295..160B} demonstrated that thermal misbalance modifies the longitudinal plasma motions generated by the nonlinear self-interaction of shear Alfv\'{e}n waves, altering both the wave steepening rate and the resulting wave amplitude. The direction of these effects is governed by the local thermal stability of the plasma. Extending this analysis to torsional Alfv\'{e}n waves, \citet{2022MNRAS.515.5151B} found that thermal misbalance likewise modifies the induced longitudinal velocity perturbation, albeit less efficiently than in the shear case, while leaving the induced density perturbation unaffected. Hence, it could be deduced that although thermal misbalance leaves linearly polarized Alfv\'{e}n waves unaffected, it plays an active role in their nonlinear evolution. This is in a sense that thermal misbalance implies a coupling scenario connected with the plasma's compressive degrees of freedom. It is this coupling scenario that requires significant attention which provides the basic motivation of the present study. It is noteworthy that the plasma-$\beta$ is well suited to analyzing such perturbed media because it captures variations in thermal and magnetic pressure within a single non-dimensional parameter and is applicable across atmospheric layers as also an approximate representative of height, ranging from the photosphere to the corona \citep{2017ApJ...844..148V}.

This work determines the conditions and the timing of shock formation in torsional Alfv\'{e}n waves under thermal misbalance. The model is inviscid and non-resistive, and it describes the wave steepening up to the breaking point. However, the subsequent shock dissipation, and hence the heating rate, are not obtained here \citep[for a viscous case, see][]{2025ApJ...981....6H}. In the following section, the theoretical model, governing equations, and background conditions implemented to describe Alfv\'{e}n wave dynamics within solar magnetic flux tubes are presented. Section 3 derives the induced compressible perturbations and the nonlinear evolutionary equations, providing insight into how thermal misbalance and nonlinear effects shape the perturbations of the physical variables. Section 4 discusses the results obtained from parametric studies of the Alfv\'{e}n wave evolution under the influence of thermal misbalance. Finally, Section 5 presents conclusions on the scaling behavior of shock formation and shock times together with their implications for solar plasma seismology.

\section{Model and the governing set of equations}

The aim here is to study the time scaling behavior of Alfv\'{e}n wave shocks in solar cylindrical plasma structures in non-resistive conditions. Nonetheless, the system is not considered adiabatic as the system is thermally misbalanced. The theory under consideration here is the MHD theory. The MHD set equations for analyzing wave perturbations in solar plasmas are implemented by neglecting the dissipative terms in the momentum and induction equations, namely viscosity and magnetic diffusivity. However, due to the main interest and focus of the present study which is rooted in the non-adiabatic condition of thermal misbalance, the energy equation takes a non-zero value on the right-hand side in the MHD set equation \citep{2003ASSL..294.....G,2014masu.book.....P}
\begin{align}
	&\rho \dv{\bf v}{t} = -\nabla p + \frac{1}{4\pi} (\nabla \times {\bf B}) \times {\bf B},  \label{eq:1}\\
	&\frac{\partial \rho}{\partial t} + \nabla .(\rho {\bf v}) = 0,   \label{eq:2}\\
	&\frac{\partial {\bf B}}{\partial t} = \nabla \times ({\bf v} \times {\bf B}),   \label{eq:3}\\
	&\frac{\rho^\gamma}{\gamma -1} \dv{t} (\frac{p}{\rho^\gamma}) = - \rho  \emph{Q}(\rho,T),   \label{eq:4}\\
	&p = \frac{k_{_{B}} \rho T}{m},   \label{eq:5}\\
	&\nabla\cdot{\bf B} = 0,   \label{eq:6}
\end{align} 
It could be readily noticed that the role of thermal misbalance that acts as the sole source of non-ideal behavior is located on the right-hand side of Eq. (\ref{eq:4}), see also \citet{2025A&A...694A.278H}.

In the MHD set equations, the plasma density is denoted by $\rho$, the gas pressure by $p$, and the adiabatic index by $\gamma$. The vectors ${\bf v}$ and ${\bf B}$  respectively represent the velocity and the magnetic field. In the equation of state (Eq.~\ref{eq:5}), $k_{_{B}}$, $T$ and $m$ respectively denote the Boltzmann constant, temperature, and mean particle mass. In Equation~\eqref{eq:4}, the RHS term represents the discrepancy between an unspecified heating ($\mathcal{H}$) and optically thin radiative cooling ($\mathcal{L}$) processes, both expressed as functions of density and temperature of solar atmosphere plasmas. We account for this discrepancy through the heating-cooling function $\emph{Q}(\rho,T)$, defined in the literature by $\mathcal{L}(\rho,T) - \mathcal{H}(\rho,T)$ \citep{Parker1953}. The radiative cooling function is described by the standard power-law form $\chi \rho T^{\beta}$, where the coefficient $\chi$ and the exponent $\beta$ are obtained by fitting to spectrometric atomic-database calculations \citep{Dere2023}. The functional form of the heating remains unconstrained, as the underlying physical mechanism is still unknown. We note that the power-law parametrization expressed by $\emph{h} \rho^{a} T^{b}$ is the most commonly used form among the solar physics researchers. Building on this, \citet{Kolotkov2020} utilized seismological signatures of slow modes affected by thermal misbalance to constrain the exponents $a$ and $b$, while the coefficient $\emph{h}$ can be determined by assuming an isothermal initial equilibrium \citep{Kolotkov2019}.

Plasma structures in the solar atmosphere are predominantly shaped by the surrounding magnetic fields. Observations consistently reveal smaller-scale plasma structures arranged as rope-like or stranded bundles around magnetic field lines, forming the fine structures of thin magnetic flux tubes. In turn, these flux tubes collectively form both open and closed larger-scale magnetic configurations such as loops, jets, and plumes. As such, the flux tube provides the most natural mathematical topology for describing solar atmospheric waveguides \citep{2005psci.book.....A}. To provide a more realistic model of Alfv\'{e}n wave propagation in solar flux tubes, \citet{1999PhLA..252..222Z} and, subsequently, \citet{2010A&A...517A..29V} developed a torsional description of the wave dynamics, formulated within the second order thin flux tube approximation which is better suited to circularly polarized waves. \citet{2012A&A...544A.127V} further demonstrated that this torsional description preserves the efficiency of nonlinear steepening in driving energy cascades within solar magnetic structures. They also showed that such steepening, contrary to the shear plane wave picture, is independent of the plasma-$\beta$ within a homogeneous, untwisted, non-rotating flux tube, implying that treating circularly polarized waves with the plane wave approach would lead to inaccurate results. This promoted the need for wave representation regarding cylindrical structures to shift toward the torsional dynamics approach. This choice is also physically appropriate, especially once a flux tube departs from perfect homogeneity, as every realistic solar magnetic structure does, only the torsional mode retains the character of a pure Alfv\'{e}n wave \citep{2012ApJ...753..111G,2026NatAs..10...42M}.

In order to comply with the aims of the present study, for modeling a magnetic flux tube hosting weakly nonlinear Alfv\'{e}n waves evolving under the influence of thermal misbalance, we consider an initially static flux tube embedded in a static ambient medium. The equilibrium density, temperature and gas pressure internal to the tube are denoted by $\rho_0$, $T_0$ and $p_0$, respectively, while the equilibrium magnetic field, directed along the tube axis, is denoted by $B_{z_0}$. Furthermore, adopting the torsional view via rewriting the MHD Equations~\eqref{eq:1}-\eqref{eq:6} using the torsional physical parameters \citep{2010A&A...517A..29V} of vorticity ($\Omega$), magnetic twist ($\emph{J}$) in dimension of current density, radial derivative of the radial velocity component ($\emph{V}$), and longitudinal velocity of bulk flow along the tube ($\emph{u}$), as introduced in the literature \citep[e.g.][]{1999PhLA..252..222Z,2011A&A...526A..80V,2017ApJ...844..148V}, the perturbed torsional MHD equations, including the non-adiabatic term of thermal misbalance for an untwisted, non-rotating magnetic flux tube, are then written as \citep{2022MNRAS.515.5151B}

\begin{equation}\label{eq:7}
	\begin{aligned}
		\frac{\partial \Omega}{\partial t} - \frac{B_{z_0}}{4\pi\rho_{_0}}\frac{\partial J}{\partial z} &=\frac{B_{z_0}}{4\pi\rho_{_0}} \left[\frac{B_{z}}{B_{z_0}}-\frac{\rho}{\rho_{_0}}\right]\frac{\partial J}{\partial z} \\
		&\quad- 2V \Omega - \emph{u} \frac{\partial \Omega}{\partial z} - \frac{J}{4\pi\rho_{_0}} \frac{\partial B_{z}}{\partial z},
	\end{aligned}
\end{equation}

\begin{align}\label{eq:8}
	\rho_{_0}\frac {\partial \emph{u}} {\partial t} + \frac{\partial p}{\partial z} = -\frac{R^2}{4\pi} J \frac{\partial J}{\partial z},
\end{align}

\begin{align}\label{eq:9}
	\begin{split}
		&p + \frac{B_{z_0}B_{z}}{4\pi} - \frac{A_{_0}\rho_{_0}}{2\pi} \left[\frac {\partial V} {\partial t}  + \frac{B_{z_0}}{8\pi \rho_{_0}} \frac{\partial^{2} B_{z}}{\partial z^{2}}\right]- P_{T}^{ext} \\
		&\quad\quad\quad\quad\quad\quad\quad\quad = \frac{A_{_0}}{8\pi^2} J^2 - \frac{A_{_0}\rho_{_0}}{2\pi} \Omega^2,
	\end{split}
\end{align}

\begin{align}\label{eq:10}
	\frac {\partial \rho} {\partial t} + 2\rho_{_0}V + \rho_{_0} \frac{\partial \emph{u}}{\partial z} = 0,
\end{align}

\begin{align}\label{eq:11}
	\frac {\partial J} {\partial t} - B_{z_0} \frac{\partial \Omega}{\partial z} = B_{z} \frac{\partial \Omega}{\partial z} - \frac{\partial}{\partial z} (J \emph{u}) - 2JV,
\end{align}

\begin{align}\label{eq:12}
	\frac {\partial B_{z}} {\partial t} + 2B_{z_0} V = 0,
\end{align}

\begin{align}\label{eq:13}
	\left(\frac{\partial }{\partial t} + \frac{1}{\tau_{_2}}\right) p - C_{_S}^2 \left(\frac{\partial }{\partial t} +  \frac{1}{\tau_{_1}}\right) \rho = 0.
\end{align}
where the cross-sectional area of the magnetic flux tube is denoted by $A_{_0}$, while $B_{z}$ and $P_{T}^{ext}$ correspond to perturbations of the axial magnetic field intensity and the total pressure in the surrounding perimeter external to the magnetic flux tube, respectively. It is noteworthy that the quantities carrying the subscript $0$ (e.g., $\rho_{_0}$, $p_{_0}$, $T_{_0}$, $B_{z_0}$) denote equilibrium values, whereas the perturbed physical variables carry no subscript (e.g., $\rho$, $p$, $B_{z}$, $u$, $V$, $\Omega$, $J$). The sound speed inside the tube ($C_{_S}$) is also obtained by $\sqrt{\gamma k_{_{B}} T_{_0} m^{-1}}$. The quadratic perturbation terms are collected as effective nonlinear terms on the RHS of Eqs.~\eqref{eq:7}-\eqref{eq:13} \citep{2011A&A...526A..80V}. The nonlinear term on the RHS of Eq.~\eqref{eq:8} represents the ponderomotive force, while the two terms on the RHS of Eq.~\eqref{eq:9} represent the magnetic tension and centrifugal forces, respectively. To isolate the basic form of the equations governing the nonlinear dynamics driven solely by thermal misbalance, we adopt, in Eqs.~\eqref{eq:7}-\eqref{eq:13}, an initial condition that neglects the initial shear flow — despite this being a prominent feature of solar magnetic structures such as jets. Importantly, \citet{2017ApJ...844..148V} showed that once the initial flow is neglected, the nonlinear forces on the right-hand side of Eq.~\eqref{eq:9} cancel each other out, leaving the ponderomotive force as the only nonlinear force that continues to contribute to the plasma dynamics inside the flux tube. Furthermore, because the linear relationship between magnetic twist and vorticity \citep{2012A&A...544A.127V} is unaffected by thermal misbalance, at this stage of the analysis we are justified in omitting the nonlinear forces on the right-hand side of Eq.~\eqref{eq:9} only in the absence of an initial shear flow. Also here, $\tau_{_1}$ and $\tau_{_2}$ in Eq.~\eqref{eq:13} are the characteristic timescales associated with the cooling and heating processes, defined by \citep{Kolotkov2019}

\begin{equation}\label{eq:14}
	\begin{split}
		\begin{cases}
			\tau_{_1} \hspace*{+.1cm} = \gamma C_V \left[\emph{Q}_T-\left(\frac{\rho_{_0}}{T_0}\right) \emph{Q}_\rho\right]^{-1},\\
			\\
			\tau_{_2}= C_V \left[\emph{Q}_T\right]^{-1}.
		\end{cases}
	\end{split}
\end{equation}
where $C_V=k_{_{B}}/[(\gamma-1)m]$ is the specific heat capacity at constant volume per unit mass. In Eq. (\ref{eq:14}), $\emph{Q}_T$ and $\emph{Q}_\rho$ denote the partial derivatives of the heating-cooling function with respect to temperature at constant density and with respect to density at constant temperatures, respectively. It is imperative to note that we can adopt the seismologically determined values of these characteristic timescales using the seismological models based on the direct effects thermal misbalance has on the slow oscillations in various layers and structures in solar atmosphere \citep{Kolotkov2020}. It is instructive to note that our results may also point toward a new, potentially more precise seismological approach for diagnosing these characteristic timescales, since Alfv\'{e}n shocks are directly detectable as distinctive brightening events in the solar/stellar atmosphere, making them valuable and efficient observational diagnostics \citep{2018NatPh..14..480G}.

Upon combining Equations~\eqref{eq:7}--\eqref{eq:13} and rearranging the compressible terms, we derive a relation between the perturbed longitudinal velocity and the perturbed magnetic twist, given by \citep{2022MNRAS.515.5151B}

\begin{equation}\label{eq:15}
	\begin{aligned}
		&\left(C_{_A}^2+C_{_S}^2\right)\frac{\partial}{\partial t}\left[\rho_{_0} \mathcal{\hat{D}}_{_{T}} \emph{u} + \frac{A_{_0}}{8\pi^2} \frac{\partial^2 J^2}{\partial t \partial z}\right]\\
		&\quad + \left(C_{_A}^2+C_{_{SQ}}^2\right) \frac{1}{\tau_{_2}}\left[\rho_{_0} \mathcal{\hat{D}}_{_{TQ}} \emph{u} + \frac{A_{_0}}{8\pi^2} \frac{\partial^2 J^2}{\partial t \partial z}\right] = 0,
	\end{aligned}
\end{equation}
where the differential operators $\mathcal{\hat{D}}_{_{T,TQ}}$ are representatives of $\partial^2/\partial t^2 - C_{_{T,TQ}}^2 \partial^2/\partial z^2$ in which $C_{_{T}}$ is the cusp speed as $C_{_{T}}^2=C_{_{A}}^2C_{_{S}}^2\left(C_{_{A}}^2+C_{_{S}}^2\right)^{-1}$, and $C_{_{TQ}}$ is the cusp speed modified by thermal misbalance which is obtained by $C_{_{TQ}}^2=C_{_{A}}^2C_{_{SQ}}^2\left(C_{_{A}}^2+C_{_{SQ}}^2\right)^{-1}$ \citep{Zavershinskii2019}. In these relations, $C_{_{SQ}}$ is the modified sound speed by thermal misbalance while $C_{_{A}}$ is the Alfv\'{e}n speed of the system defined by
\begin{equation}\label{eq:17}
	C_{_{SQ}}^2=\frac{\tau_{_2}}{\tau_{_1}}C_{_{S}}^2 \hspace*{.1cm}, \hspace*{.2cm}  C_{_{A}}^2=\frac{B_{_{0}}^2}{4\pi\rho_{_{0}}}.
\end{equation}

As evident, thermal misbalance has no direct effect on the Alfv\'{e}n speed, however, the modified sound speed is dependent on the ratio of the two thermal misbalance characteristic timescales. To derive Eq.~\eqref{eq:15}, we also made use of the fact that the magnetic twist ($J$) and the vorticity ($\Omega$) vectors are in phase and are linearly related through a coefficient determined by the background magnetic field and the Alfv\'{e}n speed, as also employed by \citet{2017ApJ...844..148V,2025ApJ...981....6H}, in the form $J = -\frac{B_{_{0}}}{C_{_{A}}}\Omega$.

\begin{figure*}[ht!]
	\centering\includegraphics[width=.33\linewidth]{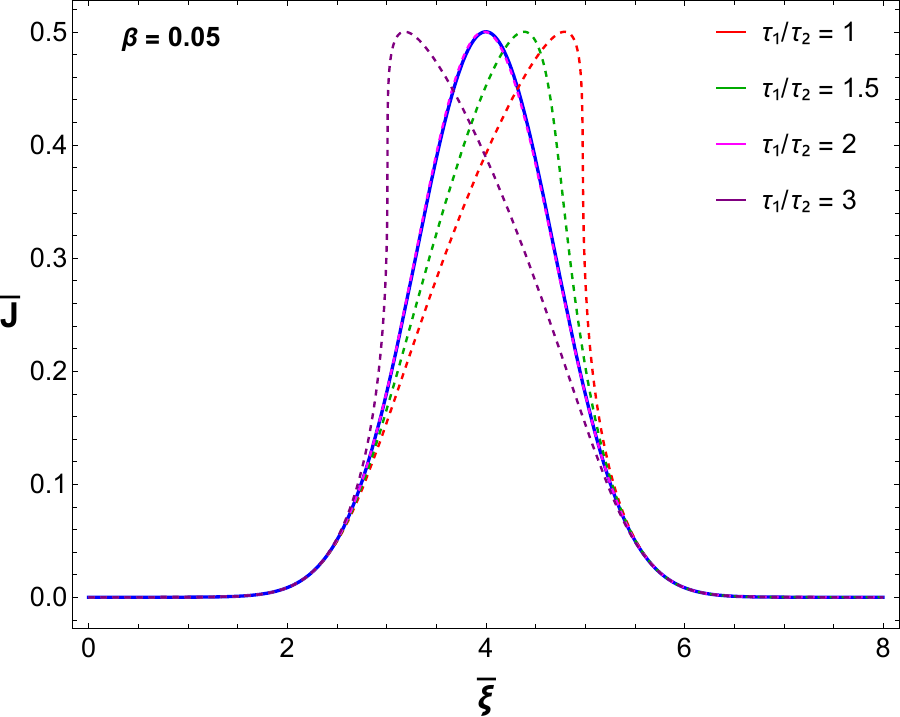}
	\centering\small (a)
	\hfil
	\centering\includegraphics[width=.33\linewidth]{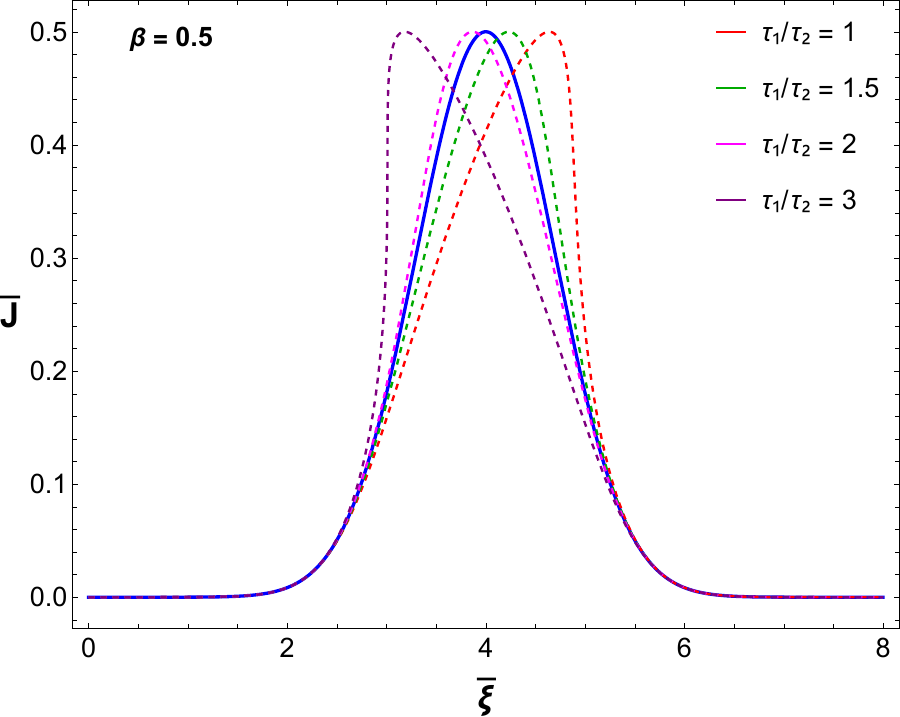}
	\centering\small (b) 
	\hfil
	\centering\includegraphics[width=.33\linewidth]{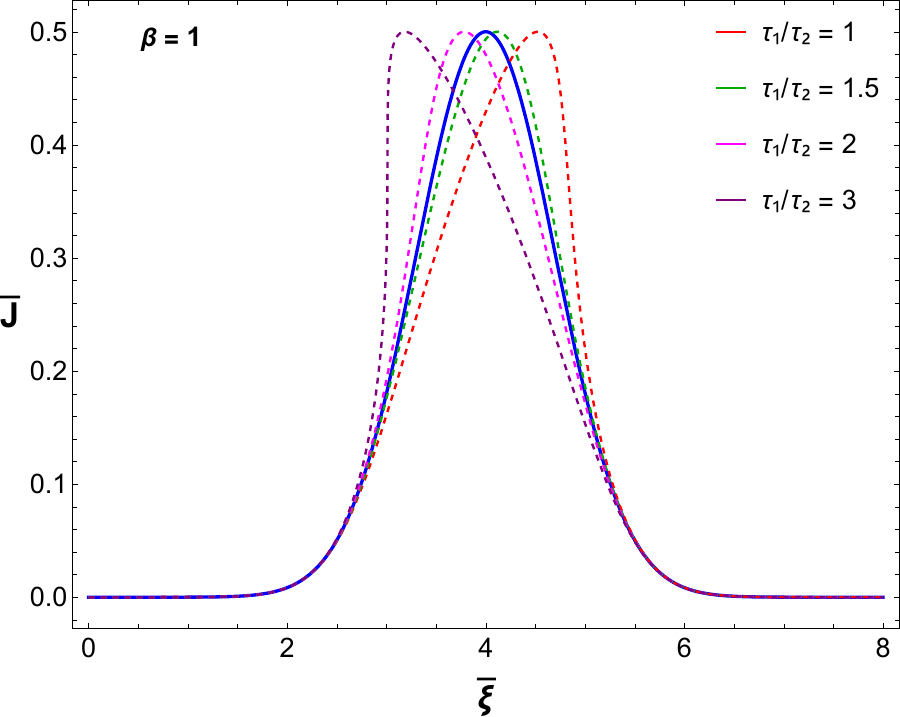}
	\centering\small (c) 
	\hfil
	\centering\includegraphics[width=.33\linewidth]{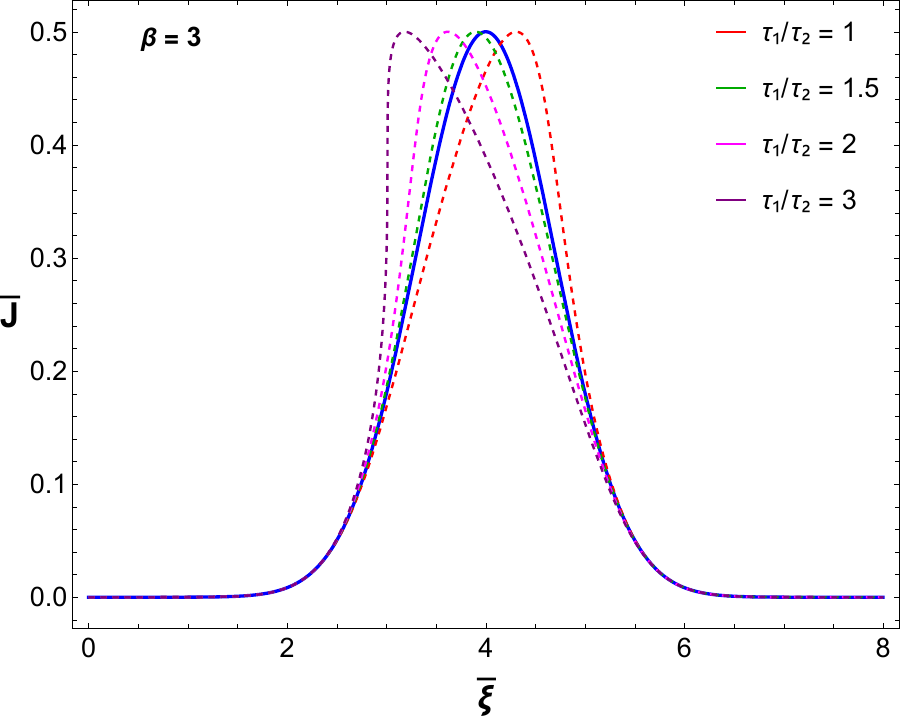}
	\centering\small (d)
	\hfil
	\caption{Steepening behavior of an Alfv\'{e}n wave, illustrated through the evolution of an initial Gaussian profile (solid blue line) into the steepened profiles (dashed lines), for various values of the TM timescale ratio $\frac{\tau_{_1}}{\tau_{_2}}$ (equal to $1.0, 1.5, 2.0, 3.0$) at fixed plasma-$\beta$ of $0.05$ (a), $0.5$ (b), $1.0$ (c), and $3.0$ (d). In each panel, the steepening time is set at the shortest shock time among its curves, i.e. that of $\frac{\tau_{_1}}{\tau_{_2}}=3.0$, corresponding to the values listed in the last row of Table~\ref{table1}.}
	\label{fig1}
\end{figure*}

\section{Back reaction and evolution of Alfv\'{e}n perturbations} 

To study the formation of torsional Alfv\'{e}n shock waves, we need to derive the Alfv\'{e}n wave back-reaction relations that connect the nonlinearly induced compressible perturbations to the Alfv\'{e}n perturbations. To do so, we consider the system in a frame co-moving with the linear Alfv\'{e}n wave solution, which is not directly affected by thermal misbalance, as follows from combining the linear parts of Eqs.~\eqref{eq:7} and \eqref{eq:11} to derive the Alfv\'{e}n wave equation \citep{2010A&A...517A..29V}. As such, we define a co-moving spatial coordinate, $\xi=z-C_{_{A}}t$, which follows the wave as it propagates at the Alfv\'{e}n speed. In this new frame, we treat the wave phase as fast while allowing its amplitude to evolve on a comparatively slow timescale, which we take to be the physical time itself $\tau=t$ \citep{2000ApJ...528..767N}. Thus, Eq.~\eqref{eq:15} can be restated as

\begin{equation}\label{eq:18}
	\begin{split}
		\frac{\partial \emph{u}}{\partial \xi} - \left(\frac{1}{C_{_{A}} \tau_{_2}}\right) \emph{u} = &\frac{R^2 (C_{_{A}}^2+C_{_{S}}^2)}{8 \pi \rho_{_0} C_{_{A}}^3} \frac{\partial J^2}{\partial \xi}\\
		&- \frac{R^2 \left(C_{_{A}}^2+C_{_{SQ}}^2\right)}{8 \pi \rho_{_0} C_{_{A}}^3} \left(\frac{1}{C_{_{A}} \tau_{_2}}\right) J^2,
	\end{split}
\end{equation}    
where $R$ denotes the tube radius. For obtaining Eq.~\eqref{eq:18}, we employed the approximations of the slowly varying method \citep{2000ApJ...528..767N,2024A&A...690A..85H}. Since the weakly nonlinear perturbations vary slowly with respect to $\xi$, we retain only the lowest non-vanishing order of the $\xi$-derivatives. For the induced longitudinal velocity $\emph{u}$, which has a zeroth-order term, the first-order derivative terms in Eq.~\eqref{eq:18} are therefore neglected, as follows:

\begin{eqnarray}\label{eq:19}
	\emph{u} = \frac{R^2 \left(C_{_{A}}^2+C_{_{SQ}}^2\right)}{8 \pi \rho_{_0} C_{_{A}}^3} J^2,
\end{eqnarray}

Following the same procedure used to derive the longitudinal velocity perturbation generated by nonlinear Alfv\'{e}n perturbations in thermally active solar plasmas, we derive equations analogous to Eq.~\eqref{eq:19} that govern the remaining compressible perturbations, starting from the set of equations expressed by Eqs.~\eqref{eq:7}-\eqref{eq:13}. For $\rho, p$ and $B_{z}$, the zeroth-order terms are retained, while for $V$, which has no zeroth-order term, the first-order $\xi$-derivative is the lowest non-vanishing order and is kept, as follows

\begin{equation}\label{eq:20}
	\begin{aligned}
		&B_{z} = -\frac{R^2 B_{z_0} \left[C_{_{S}}^2 -(1-\frac{\tau_{_1}}{\tau_{_2}}) C_{_{\mathrm{A}}}^2 \right]}{8 \pi \rho_{_0} C_{_{A}}^4} J^2 , \hspace*{.2cm}\rho = \frac{R^2}{8 \pi \rho_{_0} C_{_{\mathrm{A}}}^2} J^2 ,\\
		&V = -\frac{R^2 \left[C_{_{S}}^2 -(1-\frac{\tau_{_1}}{\tau_{_2}}) C_{_{\mathrm{A}}}^2 \right]}{16 \pi \rho_{_0} C_{_{A}}^3} \hspace*{.1cm} \frac{\partial J^2}{\partial \xi} , \hspace*{.2cm} p= \frac{R^2 C_{_{SQ}}^2}{8 \pi C_{_{\mathrm{A}}}^2} J^2 .
	\end{aligned}
\end{equation} 

An interesting feature of Eqs.~\eqref{eq:19} and \eqref{eq:20} is their behavior in the ideal limit, where the effect of thermal misbalance becomes negligible. This is in a sense that the characteristic timescales $\tau_{_1}$ and $\tau_{_2}$ approach equal values while the modified sound speed $C_{_{SQ}}$ reduces to its uninfluenced value $C_{_{S}}$. Under this condition, Eqs.~\eqref{eq:19} and \eqref{eq:20} reduce to the corresponding set of equations (19) given in \citet{2012A&A...544A.127V}. Hence, thermal misbalance affects the system dynamics only through its coupling to the compressive perturbations. It is therefore notable that, as is evident from the expression for the density (Eq.~\eqref{eq:20}), thermal misbalance has no effect on the induced density perturbation. This result is consistent with the results of \citet{2022MNRAS.515.5151B} for the harmonic torsional Alfv\'{e}n drivers. The reason can be traced to the mass continuity equation, Eq.~\eqref{eq:10}, which contains two parameters of the longitudinal and the radial derivative of the radial velocities. Based on Eqs.~\eqref{eq:19} and \eqref{eq:20}, these two parameters are in opposite phase; the outcome would be that the thermal misbalance effects internal to the structures cancel each other out. Consequently, the induced density perturbation, obtained directly from Eq.~\eqref{eq:10}, is unaffected by thermal misbalance. The pressure perturbation, by contrast, is related to the density through Eq.~\eqref{eq:13} via $p=\rho_{_0}C_{_{SQ}}^{2}\rho$. To state this more clearly, the thermal misbalance enters the pressure perturbations, $p$, exclusively through the modified sound speed $C_{_{SQ}}$.

To derive the evolution equation for weakly nonlinear torsional Alfv\'{e}n waves influenced merely by thermal misbalance, we combine Eqs. (~\eqref{eq:7}) and ~(\eqref{eq:11}) in the new frame of spatial and temporal coordinates. Following \citet{2025ApJ...981....6H}, we applied the single-wave approximation, retaining only the forward-propagating wave, which reduces the second-order wave equation to a first-order evolution equation. Here as well, the first-order derivative with respect to $\xi$ is the lowest non-vanishing order, which carries the nonlinear steepening. This consequently yields

\begin{eqnarray}\label{eq:22}  
	\frac{\partial J}{\partial \tau} + \alpha \frac{\partial J^3}{\partial \xi} = 0,  
\end{eqnarray}  
where
\begin{eqnarray}\label{eq:23}
	\alpha = \frac{R^2 \left[2\left(2-\frac{\tau_{_1}}{\tau_{_2}}\right)-\gamma \beta \left(1-\frac{\tau_{_2}}{\tau_{_1}}\right)\right]}{32 \pi \rho_{_0} C_{_{\mathrm{A}}}}. 
\end{eqnarray}

The effect of thermal misbalance is reflected in the nonlinear term coefficient represented by $\alpha$. This inclusion is precisely what gives plasma-$\beta$ a role in shock formation, entering through $\alpha$ in Eq.~\eqref{eq:22}, whereas \citet{2012A&A...544A.127V} found the corresponding coefficient to be independent of plasma-$\beta$ in the absence of thermal misbalance. They further compared this torsional result with the shear wave description of Alfv\'{e}n waves, whose nonlinear coefficient depends directly on plasma-$\beta$ and therefore generally produces shock times distinct from the torsional case. In typical coronal scenarios, however, plasma-$\beta$ approaches zero, so this direct dependence vanishes and the shear wave shock times converge with that of the torsional wave \citep{2012A&A...544A.127V}. Thermal misbalance in the torsional description enters the coefficient $\alpha$ directly through the ratio of the thermal misbalance characteristic timescales (TM timescale ratio) $\tau_{_1}/\tau_{_2}$, in the term $2(2-\tau_{_1}/\tau_{_2})$, and through $\gamma\beta(1-\tau_{_2}/\tau_{_1})$, which couples the plasma-$\beta$ to the thermal misbalance. For $\tau_{_1}/\tau_{_2}=1$, $\alpha$ is independent of the plasma-$\beta$, and Eq.~\eqref{eq:22} reduces to Eq.~(21) of \citet{2012A&A...544A.127V}. Hence, $\beta$ affects the steepening only when thermal misbalance is present, while the dependence on $\tau_1/\tau_2$ remains as $\beta\to0$ (under coronal conditions), unlike in the shear wave polarization \citep{2020SoPh..295..160B}.

\section{ Results and discussion}

Equation \eqref{eq:22} is of the inviscid Cohen–Kulsrud type \citep{1974PhFl...17.2215C} describing the Alfv\'{e}n shock behavior applicable to thermally active plasmas in the context of solar cylindrical plasma configurations. This nonlinear differential equation admits the analytical solution as 

\begin{eqnarray}\label{eq:24}
	J(\xi,\tau)=\mathrm{a} \hspace*{.1cm} \emph{f}\left(\xi-3 \alpha J(\xi,\tau)^2 \tau\right),
\end{eqnarray}
where the function $\emph{f}$ depends on the initial profile, and the coefficient $\mathrm{a}$ represents the amplitude of the magnetic twist, determined from the initial conditions. Recall that the magnetic twist parameter ($J$) represents the azimuthal component of the magnetic field perturbation ($B_{_\phi}$) per unit flux tube radius ($R$) \citep{2010A&A...517A..29V}. Normalizing $J$ by $B_{z_0}/R$ therefore yields the dimensionless magnetic twist $\bar{J}$, and the corresponding normalized form of Eq.~\eqref{eq:22} to be

\begin{eqnarray}\label{eq:25}  
	\frac{\partial \bar{J}}{\partial \bar{\tau}} + \bar{\alpha} \frac{\partial \bar{J}^3}{\partial \bar{\xi}} = 0,  
\end{eqnarray}
where we have
\begin{eqnarray}\label{eq:26} 
	\bar{\alpha}=\frac{1}{8} \left[2\left(2-\frac{\tau_{_1}}{\tau_{_2}}\right)-\gamma \beta \left(1-\frac{\tau_{_2}}{\tau_{_1}}\right)\right].  
\end{eqnarray}

We note that $\xi$ and $\tau$ are further normalized by the wavelength ($\bar\xi=\xi/\lambda$) and period of the Alfv\'{e}n wave under consideration ($\bar\tau=\tau/P$, with $P$ the wave period and $\lambda=C_{\rm A}P$), respectively. The shock time ($\tau_{\rm shock}$), being proportional to the inverse of $|\alpha|$, is consequently normalized by the wave period. We define the shock time as the breaking time of the characteristics of Eq.~\eqref{eq:25}, the first instant at which $\partial\bar J/\partial\bar\xi$ becomes infinite. Thus, $\bar\tau_{\rm shock}=1\Big/\min\left[6 \left|\bar\alpha\right|\,\bar J_0\,\dfrac{d\bar J_0}{d\bar\xi}\right]$,
where $\bar J_0(\bar\xi)$ is the initial profile. It is noteworthy that when the TM timescale ratio in Eq.~(\ref{eq:26}) equals unity -- indicating the absence of thermal misbalance -- the nonlinear coefficient becomes independent of the plasma-$\beta$. This is while the solution given by Eq.~(\ref{eq:24}) reduces to the corresponding solution (Eq.~(22)) of \citet{2012A&A...544A.127V}. 

\begin{figure*}[ht!]
	\centering\includegraphics[width=.46\linewidth]{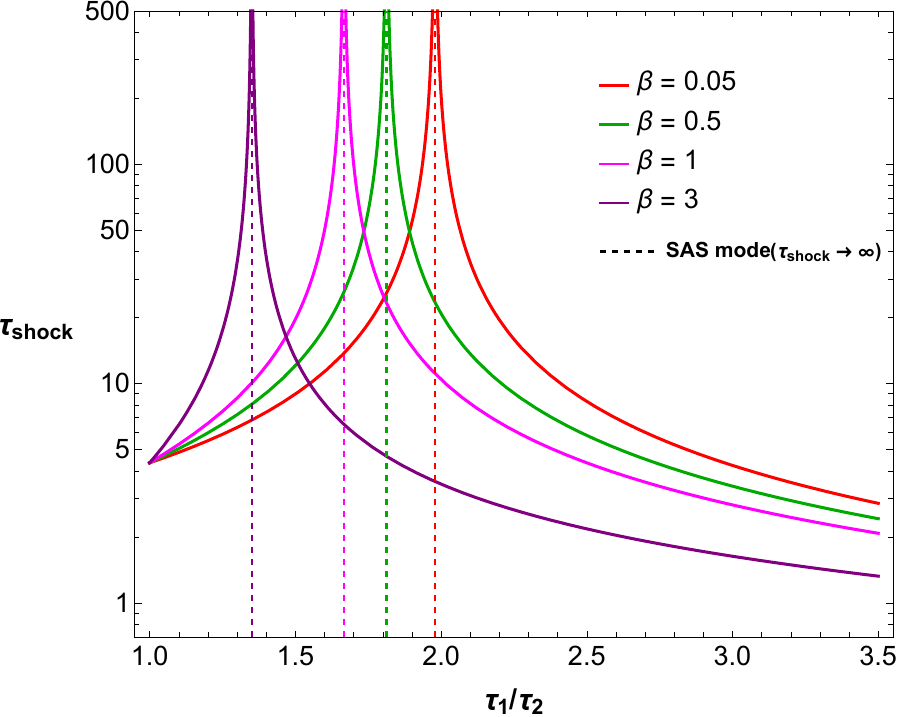}
	\centering\small  (a)
	\hfil
	\centering\includegraphics[width=.46\linewidth]{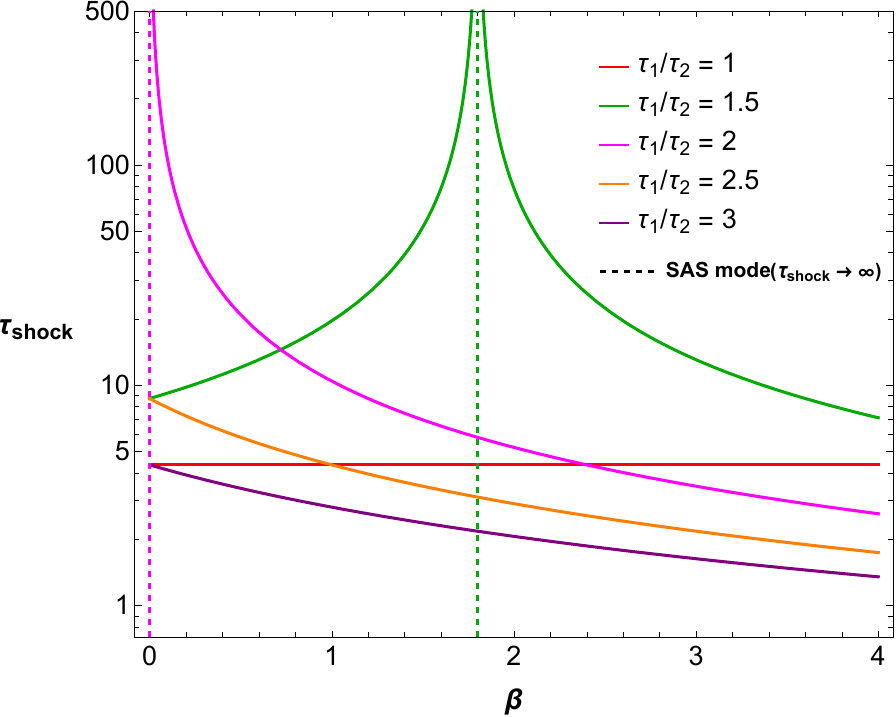}
	\centering\small  (b)
	\vfil
	\caption{Shock time of weakly nonlinear Alfv\'{e}n waves as a function of the TM timescale ratio (a) and of the plasma-$\beta$ (b), shown for various values of the plasma-$\beta$ (equal to $0.05, 0.5, 1.0, 3.0$) in (a) and of the TM timescale ratio (equal to $1.0, 1.5, 2.0, 2.5, 3.0$) in (b). The dashed lines mark the SAS points, at which the shock time diverges and shock formation is suppressed.}
	\label{fig2}
\end{figure*}

Equation~\eqref{eq:22} describes the nonlinear evolution of Alfv\'{e}n waves in a flux tube whose equilibrium is initially static, i.e. without background flows. Any flows arise from the nonlinear interaction of the wave itself, not from activity at or beneath the solar surface. Equilibrium flows, such as the shear flow in jets, are known to accelerate the steepening \citep{2021ApJ...906...70F}. This static-equilibrium assumption significantly reduces the influence of the external pressure on the internal Alfv\'{e}nic perturbation dynamics, especially when the density contrast between the interior and exterior of the flux tube strongly favours the internal density, which is a characteristic of the solar magnetic structure. Coronal loops and plumes are examples where this is a reasonable approximation.

Thermal misbalance manifests across a wide range of temperatures, from about $2.7\times10^4$ K, where the plasma becomes optically thin in the chromosphere \citep{2014masu.book.....P,2020SoPh..295..160B}, up to several million Kelvins in coronal plasmas \citep{Kolotkov2019}. Covering this range of plasmas when studying Alfv\'{e}n shock behavior therefore requires analyzing Eq.~(\ref{eq:25}) across a consistent range of plasma-$\beta$ values; from very small values around $0.05$, consistent with hot, sparse coronal plasmas, to values of $1.0$--$3.0$, characteristic of cold, dense chromospheric plasmas. The TM timescale ratio similarly depends on the ambient plasma conditions, typically ranging between $1.0$ and $3.0$ across the different plasma types found in the solar atmosphere. These values are representative estimates based on the theoretical and seismological results of \citet{Kolotkov2019, Kolotkov2020}, not a height profile. The model is local, so $\beta$ and $\tau_1/\tau_2$ should be read as the values at a given height. Figure~\ref{fig1} illustrates the evolution of an initially Gaussian profile, obtained as the solution of Eq.~(\ref{eq:25}) via the analytical expression in Eq.~(\ref{eq:24}), for a typical set of representative solar atmospheric conditions. The initial zero-time profile is shown as a blue solid line, while the steepened profile is shown as a dashed line, for each combination of the plasma-$\beta$ and TM timescale ratio. Figure~\ref{fig1}(a--d) shows, for four fixed values of the plasma-$\beta$, how the TM timescale ratio governs the nonlinear coefficient of Eq.~(\ref{eq:26}), and hence both the direction (forward or backward) and the rate (faster or slower) of the steepening as it tends toward shock formation when approaching the shock time. The interplay with the plasma-$\beta$ is seen by comparing the four panels, and its dependence is shown in Fig.~\ref{fig2}.  

Under coronal conditions ---low-density plasmas with very small plasma-$\beta$ values (e.g., $\beta=0.05$)--- at a TM timescale ratio of around $2.0$, the dimensionless nonlinear coefficient $\bar{\alpha}$ in Eq.~(\ref{eq:26}) approaches zero, and the shock time ($\tau_{\rm shock}$) correspondingly diverges to very large values. This behavior is shown as the magenta dashed line in Fig.~\ref{fig1}(a), where the wave profile remains non-shock-like and stable, with an amplitude close to its initial (zero-time) value. We term this regime as the suppressed Alfv\'{e}n shock (SAS) mode. The same behavior is seen in Fig.~\ref{fig2}(a) (red dashed line), which is evident from the asymptotic trend of the magenta line in Fig.~\ref{fig2}(b) as plasma-$\beta$ approaches zero. This is further confirmed by Table~\ref{table1}, which lists the corresponding values for the plasma-$\beta$ of $0.05$ at a TM timescale ratio of $2.0$. Since $\tau_1$ typically exceeds $\tau_2$, this condition is realized especially at temperatures of $1.0$--$3.0$ MK in coronal magnetic structures such as hot coronal loops \citep{Kolotkov2019}. The same suppression effect is also observed for other combinations of plasma-$\beta$ and TM timescale ratios, as seen near the asymptotic points in Fig.~\ref{fig2}(a,b) and reflected in Table~\ref{table1} by relatively large normalized shock times compared with other entries. 

This suppressed-shock phenomenon also marks a turning point in the steepening direction, shifting between backward and forward propagation (compare the curves for $\tau_1/\tau_2=1.0$ and $3.0$ in each panel of Fig.~\ref{fig1}), a phenomenon first identified by \citet{2020SoPh..295..160B} from numerical solutions of nonlinear shear Alfv\'{e}n waves under chromospheric conditions, where it was characterised via a steepening time, $\tau_{st}$. As Fig.~\ref{fig2}(a,b) shows, this phenomenon is not restricted to the low plasma-$\beta$ limit, since Eq.~\eqref{eq:25} imposes no such restriction; it recurs across the full range of the plasma-$\beta$ values considered here. However, these SAS points -- where the nonlinear coefficient in Eq.~(\ref{eq:26}) vanishes -- exist only for TM timescale ratios between $1.0$ and $2.0$. Outside of this interval, no SAS condition exists at any value of the plasma-$\beta$.

It is also instructive to note that; as Figs.~\ref{fig1} and \ref{fig2}(a) further show, the dependence of the shock time on the TM timescale ratio is non-monotonic. Below the SAS point, increasing the ratio slows the steepening, so $\tau_{\rm shock}$ grows as $\tau_{_1}/\tau_{_2}$ approaches the SAS condition from below. Beyond the SAS point, this trend reverses, in such a way that $\tau_{\rm shock}$ decreases sharply and continues to fall as the ratio increases further, so that steepening becomes progressively faster with increasing ratio -- a regime accessible in hotter plasmas, where larger TM timescale ratios are typically found \citep{Kolotkov2019,Kolotkov2020}. In this post-SAS regime, larger plasma-$\beta$ values also correspond to shorter shock times at a given ratio, as seen from the relative ordering of the curves in Fig.~\ref{fig2}(a).   

\begin{deluxetable}{ccccc}
	\tablecaption{Alfv\'{e}n shock times for a few sets of plasma-$\beta$ and TM timescale ratios.\label{table1}}
	\tablehead{\colhead{$\tau_{_1}/\tau_{_2}$}&\colhead{$\beta = 0.05$}&\colhead{$\beta = 0.5$}&\colhead{$\beta = 1.0$}&\colhead{$\beta = 3.0$}}
	\startdata
	1.0 &4.3524 &4.3524 &4.3524  &4.3524\\
	1.5 &8.9535 &12.053 &19.586  &13.057\\
	2.0 &208.91 &20.891 &10.446  &3.4819\\
	2.5 &8.2903 &5.8032 &4.3524  &2.1762\\
	3.0 &4.2348 &3.4062 &2.7980  &1.6321\\
	\enddata
	\tablecomments{The table lists the Alfv\'{e}n shock times, normalized by the wave period, for representative plasma-$\beta$ values of $0.05$ (near-zero limit), $0.5$ (low), $1.0$ (typical of the mode-conversion layer), and $3.0$ (high limit), together with TM timescale ratio values of $1.0$ (representing the absence of thermal misbalance), $1.5$ (an intermediate value within the interval where suppressed shock modes can occur), $2.0$ (the SAS point in the zero-$\beta$ limit), and $2.5$, $3.0$ (values for which suppressed shocking never occurs).}
\end{deluxetable}

\section{Conclusions} 

In this study, we investigated the shock-wave formation that arises from the interaction of Alfv\'{e}n waves with magnetized and thermally active solar plasmas, a phenomenon of particular relevance to coronal heating through shock formation. We examine how thermal misbalance, as an environmental factor, affects the nonlinear evolution of Alfv\'{e}n waves propagating along solar magnetic flux tubes, and show that it introduces a more intricate interplay with the induced compressible flows than previously recognised. Specifically, we derive the expressions that govern the back reaction of the nonlinearly induced compressive perturbations on the Alfv\'{e}n wave. The resulting evolution equation describes the nonlinear steepening of the Alfv\'{e}n waves in thermally misbalanced plasmas, and enables their analysis across the range of plasma-$\beta$ and TM timescale ratios found from the chromosphere to the corona. Our main results are summarised as follows:

\begin{enumerate}
	\item Analytic expressions have been provided regarding the compressive dynamics induced by nonlinear effects connected with Alfv\'{e}n waves under the influence of thermal misbalance. The induced density perturbation is left entirely unaffected by thermal misbalance, whereas the longitudinal velocity, axial magnetic field, and radial derivative of radial velocity perturbations each acquire an explicit dependence on the TM timescale ratio, $\tau_{_1}/\tau_{_2}$, which vanishes once the two thermal misbalance timescales become equal. Using the second order thin flux tube approximation with thermal misbalance included, we obtain a generalised inviscid Cohen--Kulsrud type evolutionary equation (Eq.~\ref{eq:22}) for the magnetic twist perturbation, whose nonlinear coefficient $\alpha$ depends explicitly on both the plasma-$\beta$ and the TM timescale ratio.  
	
	\item The hybrid dependence on the plasma-$\beta$ and the TM timescale ratio gives rise to a previously unreported regime, which we choose to term the suppressed Alfv\'{e}n shock (SAS) mode. For TM timescale ratios between $1.0$ and $2.0$, with the precise value set by the plasma-$\beta$, the nonlinear coefficient vanishes, the shock time diverges, and the wave profile remains stable without experiencing any shocks (Figs.~\ref{fig1} and \ref{fig2}). Out of this condition, the shock time varies non-monotonically with the TM ratio. The SAS point acts as an extremum value where below and beyond it a rapid drop is observed producing increasingly fast shock formation at larger ratios. 
	
	\item The SAS condition also marks a reversal in the steepening direction, caused by a change in sign of the nonlinear coefficient $\alpha$: as the TM timescale ratio increases from its neutral value of $1.0$ toward $3.0$, the steepening transitions from forward to backward, an effect most pronounced at larger plasma-$\beta$ (Fig.~\ref{fig1}(d)). This generalizes the forward-to-backward transition first reported for shear Alfv\'{e}n waves in the chromosphere \citep{2020SoPh..295..160B}, and shows that the effect is not confined to the high plasma-$\beta$ regime.
	
	\item In the nonlinear regime, Alfv\'{e}n waves steepen into shocks which can dissipate wave energy as heat. Waves with sufficiently short periods experience shocks before reaching the tenuous upper layers \citep{2012A&A...544A.127V}, an effect accelerated by an initial shear flow \citep{2021ApJ...906...70F}, unless the TM timescale ratio lies within the SAS interval. The resulting presence or absence of Alfv\'{e}n shocks at a given height could thus indirectly diagnose the local thermal misbalance timescales. Such shocks are already detectable via their intensity signatures in the chromosphere \citep{2018NatPh..14..480G} where a further step requires seismological methods to constrain the heating function \citep{Kolotkov2020}. Spotting the SAS signatures predicted in this study would offer a promising probe of the heating function.
	
	\item Beyond local heating, Alfv\'{e}n waves may also drive plasma flow acceleration at higher altitudes. The associated ponderomotive force drives a longitudinal plasma flow along the axial background magnetic field (Eq.~\ref{eq:19}). Since we normalized the shock times to the wave period, only sufficiently long period Alfv\'{e}n waves are able to reach the outer layers before experiencing shocks. In other words, for waves whose TM timescale ratio remains close to the SAS condition, the shock time is long, so shock formation may be delayed to higher altitudes. Such delayed shocks could be relevant to solar wind acceleration; assessing this requires a model of the outer corona that includes stratification, background flow, and kinetic effects for further study.
	
	\item Parker Solar Probe has recently detected energetic protons and heavy ions near the Sun with energies substantially exceeding the predictions of existing magnetic reconnection-based acceleration models \citep{2026ApJ..1000..300D}, prompting a theoretical reassessment of the maximum particle energy achievable via magnetic reconnection \citep{2026ApJ...998L..12Y}. One possible, though still speculative, explanation is that Alfv\'{e}n shock driven particle acceleration may contribute to this observed population of energetic ions. Establishing whether the Alfv\'{e}n shocks could contribute would require kinetic modeling that includes particle confinement, which is beyond the present model.
	
\end{enumerate}

In summary, this study provides new insight into the complex interplay between thermal misbalance and the nonlinear dynamics of Alfv\'{e}n waves in solar and stellar atmospheres. Our results show that the shock formation time depends sensitively on the local plasma-$\beta$ and on the ratio of the thermal misbalance timescales, and it diverges at the SAS condition, across which the steepening direction reverses. As the model is inviscid, it determines the conditions and the time of shock formation, where in the atmosphere Alfv\'{e}n waves can steepen into shocks and release their energy as heat. These findings underline the importance of accounting for thermal misbalance in nonlinear Alfv\'{e}n wave analyzes of thermally active plasmas, in both astrophysical and laboratory plasmas. Future work should include estimating the energy deposited by the shocks, kinetic modeling of the confinement of the energized particles, which could have implications for apparently unrelated phenomena, such as the gamma-ray emission from the solar disk \citep{2018PhRvL.121m1103L,2024ApJ...973..118P,2025PhRvL.135l5201N}, together with comparisons with high-cadence spectro-polarimetric observations, for instance, from the Daniel K. Inouye Solar Telescope (DKIST), which would be valuable for testing the existence of the SAS regime and assessing its possible role in coronal heating, wind acceleration, and seismology.

\begin{acknowledgments}
S.M.H acknowledges the funding from the Iran National Science Foundation (INSF), under project No. 40401252.
\end{acknowledgments}

\bibliography{ref}{}
\bibliographystyle{aasjournalv7}

\end{document}